\documentclass[final,5p,times,twocolumn]{elsarticle}

\usepackage[utf8]{inputenc}
\usepackage{amsmath,amssymb,bm}
\usepackage{booktabs,array,multirow}
\usepackage{siunitx}
\usepackage{graphicx}
\usepackage{microtype}
\usepackage{xurl}
\usepackage[hidelinks]{hyperref}
\usepackage[nameinlink,noabbrev]{cleveref}
\usepackage{placeins}
\usepackage{dblfloatfix}
\usepackage{flushend}

\journal{International Journal of Heat and Mass Transfer}
\biboptions{sort&compress}
\graphicspath{{figures/}{./}}
\newcommand{\RE}{\mathcal{R}_{E}}
\newcommand{\Ldata}{\mathcal{L}_{\mathrm{data}}}
\newcommand{\LKD}{\mathcal{L}_{\mathrm{KD}}}
\newcommand{\Ldiag}{\mathcal{L}_{\mathrm{diag}}}
\newcommand{\Lref}{\mathcal{L}_{\mathrm{ref}}}

\begin{document}
\raggedbottom
\begin{frontmatter}

\title{Staged Transformer-guided knowledge distillation for compact three-dimensional combustor temperature-field reconstruction}

\author[bristol]{Yifan Wang}
\author[bjtu]{Hongyuan Di\corref{cor1}}
\ead{22121388@bjtu.edu.cn}
\author[bjtu]{Chaojun Wang}
\author[bjtu]{Lixin Yang}

\cortext[cor1]{Corresponding author}

\affiliation[bristol]{organization={School of Electrical, Electronic and Mechanical Engineering, University of Bristol},
  addressline={Queen's Building, University Walk},
  city={Bristol},
  postcode={BS8 1TR},
  country={United Kingdom}}

\affiliation[bjtu]{organization={School of Mechanical, Electronic and Control Engineering, Beijing Jiaotong University},
  city={Beijing},
  postcode={100044},
  country={China}}

\begin{abstract}
A staged coordinate-learning model is developed for compact reconstruction of a resolved three-dimensional combustor temperature field. The numerical reference comprises 262,255 CFD cells; 60,000 cells are used for model development and the remaining 202,255 cells form a development-excluded spatial holdout. A 117,377-parameter coordinate Transformer first establishes a high-fidelity representation with a root-mean-square error (RMSE) of 36.504 K and $R^2=0.9956$. Its response is then refined by an auxiliary Fourier-compensated Teacher and distilled into a 625-parameter Student. Across three paired trials, Teacher supervision reduces Student RMSE by $1.205\pm0.336$ K. A reduced thermal residual is subsequently applied as a derivative regularizer; in a separate three-seed comparison, its RMS magnitude is reduced by 14.9\% while temperature RMSE changes by only +0.057 K. The retained Student achieves an RMSE of 72.009 K and $R^2=0.9829$, while preserving the dominant thermal structure. Errors in high-temperature volume fraction remain below 0.63\% at thresholds of 1600--2000 K, and a volume-weighted intersection over union of 0.9482 is obtained at 1800 K. Relative to the Base Transformer, the Student contains 187.8 times fewer parameters, requires 546.9 times fewer profiler-counted dense multiply--accumulate operations, and reduces measured model-only latency by a factor of 23.1. The proposed staged framework therefore provides a compact three-dimensional temperature representation with quantified pointwise, spatial, and computational performance.
\end{abstract}


\end{frontmatter}

\section{Introduction}

Three-dimensional temperature fields are required to evaluate hot-region extent, steep thermal gradients, downstream heat transport, and thermal loading in combustors. Such fields are normally obtained by coupling momentum, turbulence, combustion, and energy models in a CFD solver. Flamelet-generated manifolds and related tabulated-chemistry methods are widely used to reduce the cost of the reacting-flow calculation while retaining the principal thermochemical state relationships \cite{peters2000turbulent,poinsot2012combustion,vanoijen2001burners,vanoijen2002counterflow,vanoijen2016fgm}. Once a resolved field has been produced, a compact coordinate-to-temperature mapping can be used for repeated spatial queries and downstream analysis without another CFD solution.

The need for accurate thermal-field representation is reinforced by recent combustion and heat-transfer studies. Full-spectrum correlated-$k$ tables have been extended to account for the nongray absorption of methane and ammonia \cite{wang2025fsck}. Spectral radiation has also been shown to affect combustor ignition and instability \cite{di2025ignition,di2025instability}, while conjugate heat transfer with radiation can substantially alter predicted liner temperatures \cite{sun2025cht}. For ammonia-containing flames, nongray radiation has been examined in liquid-fuel mixing layers, flame propagation, near-wall quenching, and turbulence--radiation interaction \cite{di2026liquid,liang2026corrugation,di2026quenching,di2026tri}. These studies demonstrate that combustor temperature fields encode coupled physical processes whose spatial organization must be evaluated in addition to scalar reconstruction error. The present dataset isolates the reacting-flow and convective thermal field by using a reference calculation without radiation.

Coordinate-based neural representations offer a continuous alternative to storing a field only at discrete cell centres. Physics-informed neural networks incorporate differential operators into training objectives \cite{raissi2019pinn,karniadakis2021piml}, and attention-based architectures provide flexible interactions between embedded coordinates \cite{vaswani2017attention,geneva2022transformers}. Fourier features can improve the representation of high-frequency coordinate dependence \cite{tancik2020fourier}. Model compression can then be pursued through knowledge distillation, in which the response of a larger model is transferred to a compact network \cite{hinton2015distilling,gou2021survey}. A pointwise error metric alone, however, does not show whether hot-region volume, spatial overlap, centroid position, or steep-gradient behavior survives compression.

In this study, a resolved methane-combustor field is reconstructed by a staged Base--Teacher--Student framework. Three contributions are made. First, a high-capacity coordinate Transformer and a 625-parameter deployment model are evaluated on a development-excluded spatial holdout. Second, Teacher supervision and diagnostic-residual regularization are isolated by separate paired three-seed comparisons. Third, the models are assessed with volume-weighted hot-region metrics, transverse profiles, orthogonal sections, extreme-error localization, parameter counts, profiler-derived dense operations, and measured inference latency. The resulting evidence connects pointwise accuracy, spatial thermal fidelity, and deployment cost within one evaluation framework.

\begin{figure*}[!tbp]
\centering
\includegraphics[width=0.99\textwidth]{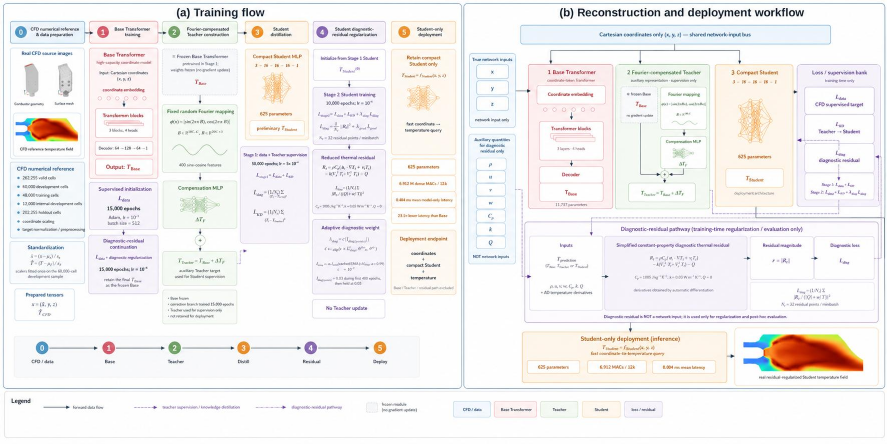}
\caption{Training and reconstruction workflow. The archived CFD field is partitioned into development and holdout cells. A Base Transformer is trained first, an auxiliary Fourier-corrected Teacher is constructed, and its outputs are distilled into a compact Student. CFD-derived density and velocity are used only in the diagnostic residual; Cartesian coordinates remain the deployment inputs.}
\label{fig:workflow}
\end{figure*}

\section{Learning and evaluation framework}

\subsection{Data, model architectures, and staged training}

The resolved CFD export contains 262,255 valid cell-centre samples. With random seed 42, 60,000 cells are selected without replacement for model development. This subset is divided into 48,000 training cells and 12,000 internal-development cells. The complementary 202,255 cells are excluded from scaler fitting, training, residual-weight selection, and checkpoint selection, and are used for the reported same-realization spatial evaluation. The partitions are summarized in \cref{tab:data}.

\begin{table}[!t]
\centering
\caption{Data partitions and their roles. Scalers are fitted on the complete 60,000-cell development sample before the training/internal-development split.}
\label{tab:data}
\resizebox{\columnwidth}{!}{%
\begin{tabular}{@{}lrl@{}}
\toprule
Subset & Cells & Role \\
\midrule
Training & 48,000 & Parameter optimization \\
Internal development & 12,000 & Hyperparameter selection \\
Development-excluded holdout & 202,255 & Final spatial evaluation \\
Central holdout slab & 7,723 & Visualization \\
\bottomrule
\end{tabular}}
\end{table}

Coordinates and temperature are standardized as
\begin{equation}
\widetilde{x}_j=\frac{x_j-\mu_{x_j}}{s_{x_j}},\qquad
\widetilde{T}=\frac{T-\mu_T}{s_T}.
\label{eq:scaler}
\end{equation}
The fitted coordinate means are $(-0.0037327,\,9.2741\times10^{-5},\,0.0820974)$ m, and the corresponding scales are $(0.0542604,\,0.0557354,\,0.1570053)$ m. The fitted temperature mean and scale are 1263.3307 and 552.4779 K, respectively. The saved cell volumes sum to \SI{0.0143810}{\cubic\metre} over the holdout.

For the Base network, the three standardized coordinates are represented as scalar tokens. A shared $1\rightarrow64$ linear map and learned token-position embeddings are followed by three Transformer blocks. Each block contains four attention heads and a $64\rightarrow128\rightarrow64$ feed-forward layer. The token representations are averaged and decoded by a $64\rightarrow128\rightarrow64\rightarrow1$ multilayer perceptron. The resulting model contains 117,377 trainable parameters. It is first trained for 15,000 epochs with Adam \cite{kingma2015adam}, a learning rate of $10^{-3}$, a batch size of 512, and global gradient clipping at 1.0. Training is continued for another 15,000 epochs at $10^{-4}$, either with or without the diagnostic term defined in \cref{eq:residual}.

An auxiliary Teacher is formed by freezing the Base and adding an independent Fourier-feature correction branch. Standardized coordinates are projected by $B=10G$, where $G\in\mathbb{R}^{3\times200}$ and $G_{ij}\sim\mathcal{N}(0,1)$. The 400 sine and cosine features are processed by a six-hidden-layer tanh network with 200 neurons per layer. The correction branch contains 281,401 trainable parameters, giving 398,778 parameters when the frozen Base is included. The branch is used to construct a training target and is not retained for Student deployment.

The Student is a $3\rightarrow16\rightarrow16\rightarrow16\rightarrow1$ tanh network with 625 parameters. For a minibatch of $N_b$ samples, its supervised and distillation losses are
\begin{align}
\Ldata &= \frac{1}{N_b}\sum_{i=1}^{N_b}
(\widetilde{T}_{s,i}-\widetilde{T}_{\mathrm{CFD},i})^2,
\label{eq:ldata}\\
\LKD &= \frac{1}{N_b}\sum_{i=1}^{N_b}
(\widetilde{T}_{s,i}-\widetilde{T}_{t,i})^2.
\label{eq:lkd}
\end{align}
During Stage 1, $\Ldata+\LKD$ is minimized for 5,000 epochs at a learning rate of $5\times10^{-4}$. Stage 2 continues for 10,000 epochs at $10^{-4}$ with the adaptively weighted diagnostic term. The residual-regularized seed-142 checkpoint is retained as the deployment Student according to the prespecified training protocol, rather than through ranking of holdout results.

Teacher supervision and diagnostic regularization are evaluated in separate controlled experiments. In the KD experiment, Data-only and Data+KD networks use the same architecture, initialization, indices, scaler, optimizer schedule, minibatch order, and 15,000-epoch stopping point for seeds 142, 242, and 342. In the Stage-2 experiment, each control and residual-regularized pair starts from the same 5,000-epoch Data+KD checkpoint and follows the same supervised minibatch sequence.

\subsection{Diagnostic residual and evaluation protocol}

A reduced thermal operator is used as a derivative-based training signal and post-processing diagnostic:
\begin{equation}
\RE=\rho C_p(uT_x+vT_y+wT_z)-k(T_{xx}+T_{yy}+T_{zz})-Q.
\label{eq:residual}
\end{equation}
The constants are $C_p=\SI{1005}{\joule\per\kilogram\per\kelvin}$, $k=\SI{0.03}{\watt\per\metre\per\kelvin}$, and $Q=0$. Density and velocity are read from the CFD export. Temperature derivatives are obtained by automatic differentiation and transformed to physical coordinates using \cref{eq:scaler}. The normalized loss is
\begin{equation}
\Ldiag=\frac{1}{N_r}\sum_{i=1}^{N_r}
\left(\frac{\mathcal{R}_{E,i}}{10^6\ \si{\watt\per\cubic\metre}}\right)^2,
\qquad N_r=32.
\label{eq:ldiag}
\end{equation}
This reduced constant-property operator supplies a consistent derivative diagnostic; it is not substituted for the reacting-flow energy equation used by Fluent.

During Student Stage 2, detached exponential moving averages of $\Lref=\Ldata+\LKD$ and $\Ldiag$ are maintained with a decay of 0.99. The effective coefficient is
\begin{equation}
\lambda_{\mathrm{diag}}=\operatorname{clip}_{[10^{-12},10^{-4}]}
\left(r_{\mathrm{diag/ref}}\,
\frac{\overline{\Lref}}{\overline{\Ldiag}+\epsilon}\right),
\label{eq:lambda}
\end{equation}
where $\epsilon=10^{-12}$. The target ratio $r_{\mathrm{diag/ref}}$ is increased linearly from 0 to 0.03 during the first 400 Stage-2 epochs and is held at 0.03 thereafter. Candidate ratios of 0, 0.01, 0.03, and 0.10 are evaluated on the 12,000-cell internal-development subset before the final value is fixed.

Pointwise metrics on the holdout include MAE, RMSE, $R^2$, median AE, P90, P95, P99, and maximum AE. All metrics are evaluated from unclipped dimensional predictions. High-temperature volume fraction is computed directly from the saved Fluent Cell Volume $V_i$:
\begin{equation}
f_V(T>T_{\mathrm{th}})=
\frac{\sum_i V_i\,\mathbf{1}(T_i>T_{\mathrm{th}})}{\sum_iV_i}.
\label{eq:volfrac}
\end{equation}
For a model hot region $M$ and CFD hot region $C$, the volume-weighted overlap and centroid metrics are
\begin{align}
\mathrm{IoU}_V &= \frac{\sum_iV_i\,\mathbf{1}(M_i\cap C_i)}
{\sum_iV_i\,\mathbf{1}(M_i\cup C_i)},
\label{eq:iou}\\
\mathrm{Dice}_V &= \frac{2\sum_iV_i\,\mathbf{1}(M_i\cap C_i)}
{\sum_iV_i\,\mathbf{1}(M_i)+\sum_iV_i\,\mathbf{1}(C_i)},
\label{eq:dice}\\
\bm{c} &= \frac{\sum_{i:T_i>T_{\mathrm{th}}}V_i\bm{x}_i}
{\sum_{i:T_i>T_{\mathrm{th}}}V_i},\qquad
d_c=\lVert\bm{c}_{\mathrm{model}}-\bm{c}_{\mathrm{CFD}}\rVert_2.
\label{eq:centroid}
\end{align}
The volume-weighted temperature error is
\begin{equation}
\mathrm{RMSE}_V=\sqrt{\frac{\sum_iV_i(T_i-T_{\mathrm{CFD},i})^2}{\sum_iV_i}}.
\label{eq:vrmse}
\end{equation}
Volume fractions, overlaps, centroids, and volume-weighted errors are evaluated on the original holdout cells; interpolation is reserved for plotting.

Extreme errors are localized with respect to the CFD temperature gradient. A KDTree is built from all 262,255 cell-centre coordinates, and a local linear model is reconstructed by inverse-distance-weighted least squares. Neighborhood sizes of 12, 20, 24, and 30 are tested. The reconstructed gradient is compared with AE through Spearman correlation, the median-gradient ratio between the top 1\% error cells and the remaining cells, and the fraction of top-1\% error cells in the inlet-side region $z<0$.

Training and post-processing are performed in Python with PyTorch \cite{paszke2019pytorch}. Dense MACs are estimated from profiler-reported FLOPs for the observed matrix operations and divided by two. Activations, normalization, reductions, embeddings, and trigonometric operations are not fully represented by this count. Model-only latency is measured in float32 on an Apple M4 Pro with PyTorch 2.8.0 and the MPS backend. A preloaded $(12000,3)$ tensor is evaluated after 20 warm-up passes, followed by 200 synchronized repetitions. Data transfer, disk access, coordinate scaling, and inverse temperature scaling are excluded.

\section{CFD numerical reference}

The archived reference field was produced with ANSYS Fluent 20.2/2020 R2 in three-dimensional, double-precision, steady, pressure-based mode \cite{ansys2020theory}. Coupled pressure--velocity treatment, pseudo-transient continuation, and warped-face gradient correction were applied. Turbulence was represented by the realizable $k$--$\varepsilon$ model with Enhanced Wall Treatment, curvature correction, and the production limiter \cite{shih1995realizable}. A partially premixed combustion model with the C-equation and a non-adiabatic FGM state relation was used. Diffusion flamelets were employed in the manifold construction \cite{vanoijen2001burners,vanoijen2002counterflow,vanoijen2016fgm}. Soot was represented by the Moss--Brookes model \cite{brookes1999predictions}; radiation, NOx, and SOx models were disabled.

The operating pressure was \SI{400}{\kilo\pascal}. Fuel was supplied at \SI{0.00525}{\kilogram\per\second} and \SI{365}{\kelvin}. The first and second air inlets supplied \SI{0.150}{\kilogram\per\second} and \SI{0.025}{\kilogram\per\second}, respectively, at \SI{703}{\kelvin}. A turbulence intensity of 5\% was imposed at all inlets. Zero gauge pressure relative to the operating pressure was specified at the outlet, and its backflow temperature was \SI{300}{\kelvin}. The vane walls were no-slip and adiabatic, while the outer combustor wall was fixed at \SI{300}{\kelvin}.

The FEPolyhedron mesh contained 262,255 cells, 1,027,089 nodes, and 1,411,806 faces. Its minimum orthogonal quality was 0.180788 and its maximum aspect ratio was 24.4108. Least-squares cell-based gradients and second-order pressure discretization were used. First-order upwind schemes were applied to momentum, turbulence, energy, progress-variable, mixture-fraction, and variance equations; second-order upwind discretization was applied to soot and nuclei.

\begin{figure*}[!tbp]
\centering
\includegraphics[width=0.99\textwidth]{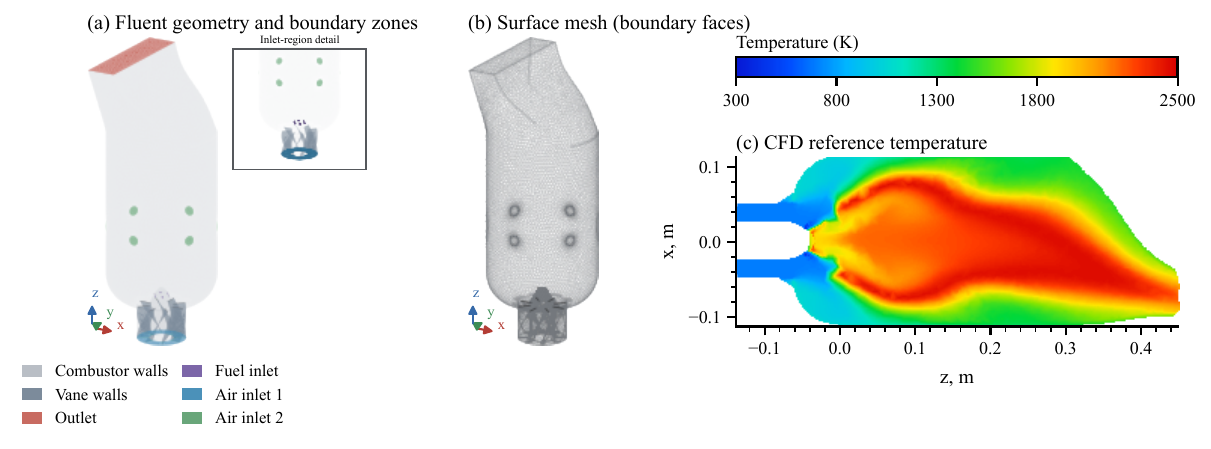}
\caption{CFD numerical reference: geometry and boundary zones, boundary-face mesh, and temperature on the representative central slab.}
\label{fig:cfd}
\end{figure*}

The archived field had a maximum temperature of \SI{2456.409}{\kelvin} and an outlet mass-weighted temperature of \SI{1801.716}{\kelvin}. Inlet and outlet mass flow rates reconstructed from the saved face fluxes were \SI{0.18025}{\kilogram\per\second} and \SI{0.1802990}{\kilogram\per\second}, corresponding to a 0.0272\% imbalance. The geometry, boundary mesh, and central temperature slab are shown in \cref{fig:cfd}. The saved restart histories decrease without sustained oscillation and provide a numerical-consistency check for the archived solution.

\section{Results and discussion}

\subsection{Reconstruction fidelity and controlled training effects}

\begin{figure*}[!tbp]
\centering
\includegraphics[width=0.99\textwidth]{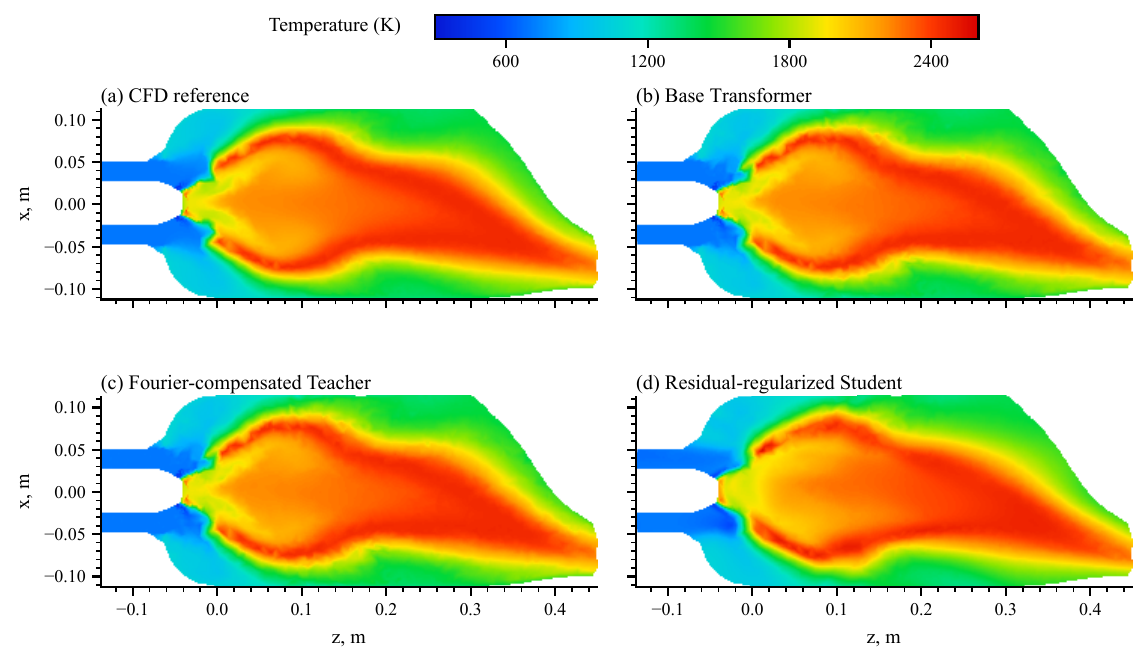}
\caption{Central-slab temperature fields for the CFD reference, Base Transformer, auxiliary Teacher, and residual-regularized Student. The slab contains 7,723 holdout cells satisfying $|y_{\mathrm{center}}|\le\SI{0.0025}{\metre}$.}
\label{fig:fields}
\end{figure*}

The highest pointwise accuracy is obtained with the Base Transformer. On the 202,255-cell holdout, its MAE and RMSE are 13.803 and 36.504 K, respectively, and $R^2=0.9956$ (\cref{tab:primary}). The corresponding median, P90, P95, and P99 absolute errors are 4.166, 34.405, 54.843, and 133.923 K. The maximum error of 1289.7 K is confined to a small steep-gradient region. As shown by the central-slab fields in \cref{fig:fields}, the broad hot core and downstream thermal wake are reproduced by all retained models. Local smoothing is more pronounced in the Student, but the global temperature topology is maintained after compression.

\begin{table}[!t]
\centering
\caption{Primary temperature metrics on the 202,255-cell holdout. Unclipped dimensional predictions are used.}
\label{tab:primary}
\resizebox{\columnwidth}{!}{%
\begin{tabular}{@{}lrrr@{}}
\toprule
Model & MAE (K) & RMSE (K) & $R^2$ \\
\midrule
Base Transformer & 13.8030 & 36.5044 & 0.995617 \\
Auxiliary Teacher & 14.2187 & 36.5326 & 0.995610 \\
Residual-regularized Student (142) & 43.4815 & 72.0090 & 0.982945 \\
\bottomrule
\end{tabular}}
\end{table}

The Fourier correction was evaluated before distillation on a geometrically masked $y=0$ grid containing 766,124 valid pixels. Reproduction errors at the original coordinates were 0.00698 K for the Base and 0.00703 K for the Teacher. On the 7,723 central-slab cells, the correction reduced absolute error in 32.4\% of cells and increased it in 67.6\%, with a median signed change of $-0.48$ K. The Teacher is therefore used as an enriched training target rather than as a replacement for the Base.

The paired training studies are consolidated in \cref{tab:training}. Teacher supervision reduces Student RMSE in all three runs, producing a mean improvement of $1.205\pm0.336$ K. In the separate Stage-2 comparison, diagnostic-residual RMS is reduced by 13.47--16.01\%, whereas the mean temperature RMSE changes by only +0.057 K. Thus, distillation improves pointwise reconstruction, while the derivative term improves consistency with the selected reduced operator. A diagnostic continuation of the Base changes its RMSE from 36.5818 to 36.5044 K but increases residual RMS by 1.492\%, confirming that the regularizer must be assessed through controlled, architecture-specific comparisons.

\begin{table*}[!tbp]
\centering
\caption{Paired holdout results for knowledge distillation (KD) and diagnostic-residual regularization. For each row, the modified model shares its initialization, data order, and optimization schedule with the control.}
\label{tab:training}
\footnotesize
\renewcommand{\arraystretch}{0.92}
\begin{tabular}{@{}llrrrr@{}}
\toprule
Study & Seed & Control RMSE (K) & Modified RMSE (K) & $\Delta$RMSE (K) & $\Delta$RMS $\RE$ (\%) \\
\midrule
KD: Data only $\rightarrow$ Data+KD & 142 & 71.445 & 70.444 & -1.001 & -- \\
& 242 & 72.061 & 70.468 & -1.593 & -- \\
& 342 & 73.480 & 72.460 & -1.020 & -- \\
& Mean & -- & -- & $-1.205\pm0.336$ & -- \\
\addlinespace
Stage 2: control $\rightarrow$ diagnostic & 142 & 71.936 & 72.009 & +0.073 & -16.006 \\
& 242 & 72.072 & 72.053 & -0.019 & -13.470 \\
& 342 & 71.905 & 72.022 & +0.117 & -15.149 \\
& Mean & -- & -- & +0.057 & -14.875 \\
\bottomrule
\end{tabular}
\end{table*}

\subsection{Thermal structure, error localization, and deployment cost}

\begin{figure*}[!tbp]
\centering
\includegraphics[width=0.74\textwidth]{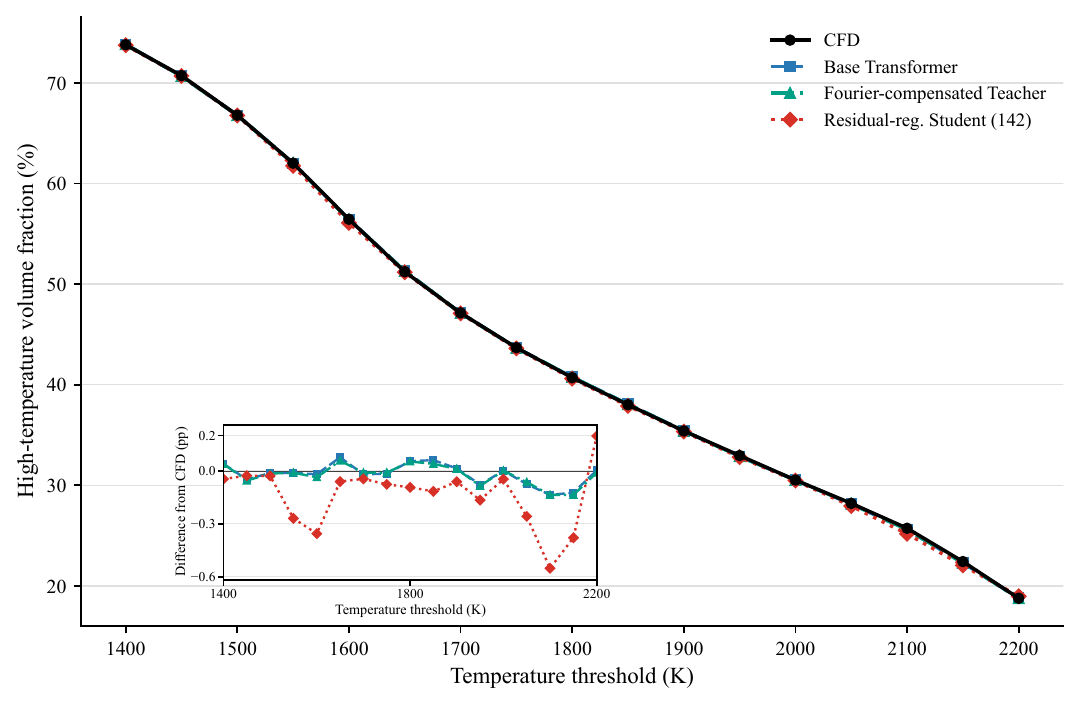}
\caption{Volume-weighted high-temperature fraction over the holdout. The inset gives signed model-minus-CFD differences in percentage points.}
\label{fig:volfrac}
\end{figure*}

Compression affects pointwise temperature accuracy more strongly than bulk high-temperature structure. At thresholds of 1600, 1800, and 2000 K, the CFD hot-volume fractions are 56.451\%, 40.699\%, and 30.513\%, respectively. The Student gives 56.095\%, 40.606\%, and 30.466\%, for relative errors of $-0.630\%$, $-0.229\%$, and $-0.154\%$. Threshold-dependent behavior is shown in \cref{fig:volfrac}, and the overlap results are summarized in \cref{tab:thermal}.

\begin{table*}[!tbp]
\centering
\caption{Volume-weighted thermal-structure metrics on the original holdout cells. Volume-fraction errors are reported relative to the CFD value.}
\label{tab:thermal}
\small
\begin{tabular}{@{}rrrrrrr@{}}
\toprule
Threshold (K) & CFD fraction (\%) & Base error (\%) & Student error (\%) & Student $\mathrm{IoU}_V$ & Student $\mathrm{Dice}_V$ & Centroid error (mm) \\
\midrule
1600 & 56.45097 & -0.034 & -0.630 & 0.937251 & 0.967609 & 0.294 \\
1800 & 40.69937 & +0.135 & -0.229 & 0.948162 & 0.973392 & 0.432 \\
2000 & 30.51252 & +0.001 & -0.154 & 0.933346 & 0.965524 & 0.377 \\
\bottomrule
\end{tabular}
\end{table*}

\begin{figure*}[!tbp]
\centering
\includegraphics[width=0.82\textwidth]{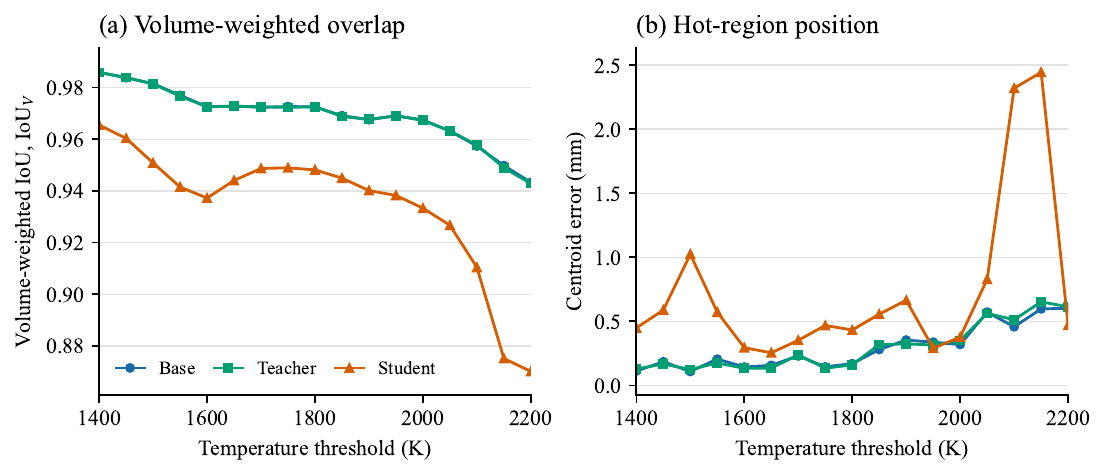}
\caption{Volume-weighted hot-region overlap and centroid error as functions of temperature threshold.}
\label{fig:overlap}
\end{figure*}

\begin{figure*}[!tbp]
\centering
\includegraphics[width=0.82\textwidth]{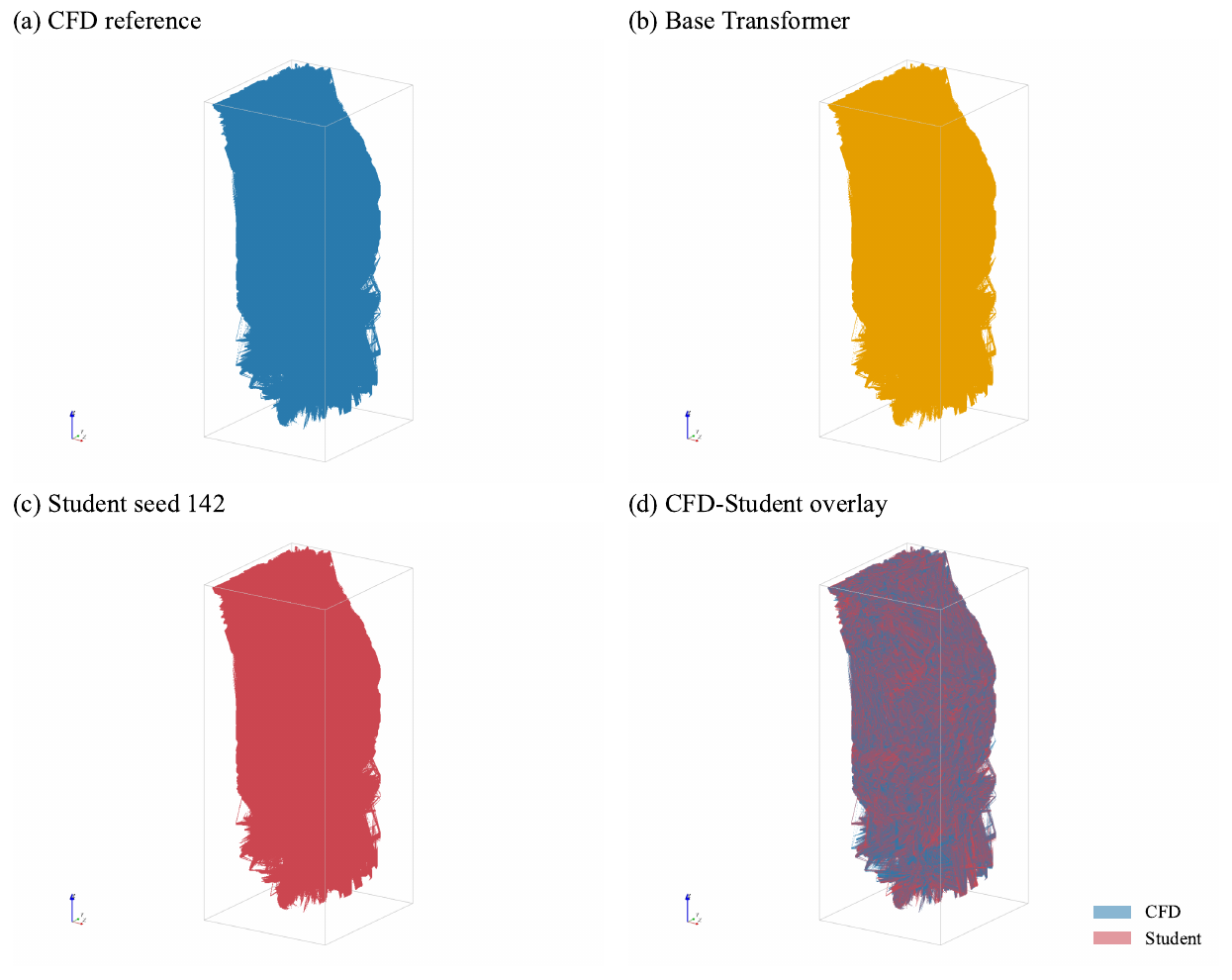}
\caption{Three-dimensional 1800 K iso-surfaces for the CFD reference, Base, Student, and CFD--Student overlay. The surfaces are visualizations; reported metrics are evaluated on raw cells.}
\label{fig:isosurface}
\end{figure*}

At 1800 K, the Base and Student achieve $\mathrm{IoU}_V=0.9725$ and 0.9482, respectively. The Student Dice coefficient is 0.9734 and its centroid displacement is 0.432 mm. The ranking of the models is preserved by volume weighting: $\mathrm{RMSE}_V$ is 38.619 K for the Base, 38.660 K for the Teacher, and 59.340 K for the Student. The threshold scan and the corresponding 1800 K surfaces are displayed in \cref{fig:overlap,fig:isosurface}.

\begin{figure*}[!tbp]
\centering
\includegraphics[width=0.98\textwidth]{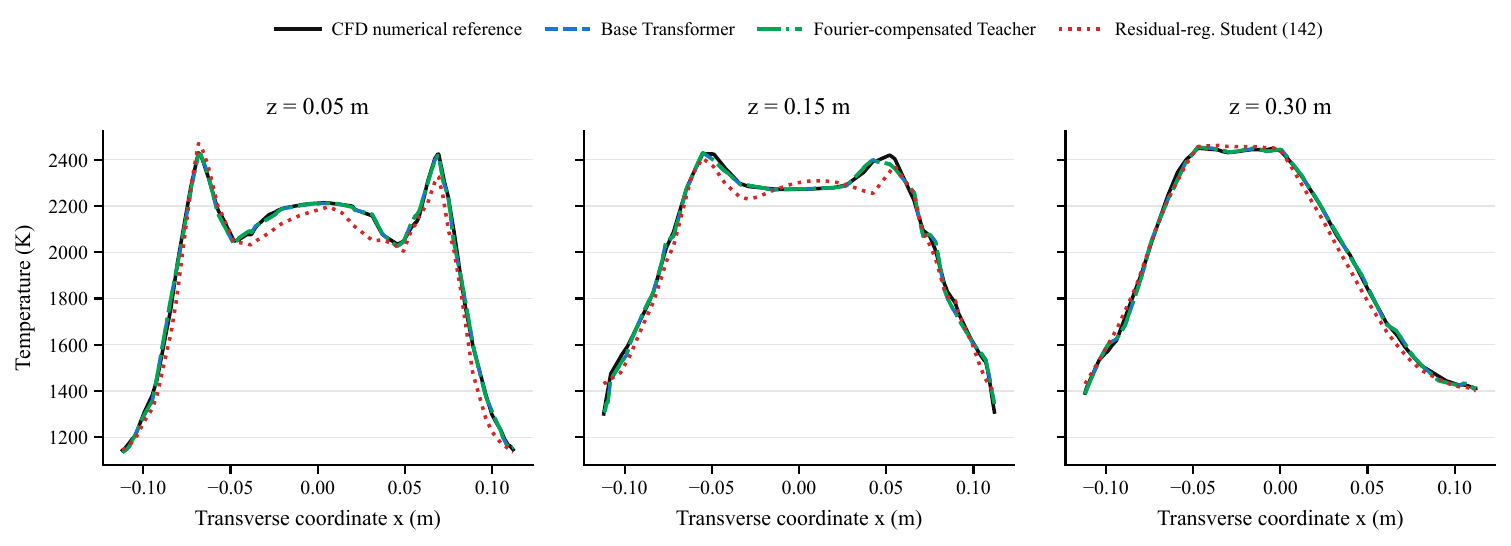}
\caption{Unsmoothed transverse temperature profiles at three axial stations.}
\label{fig:profiles}
\end{figure*}

Transverse profiles provide a more local assessment of the hot core. At $z=0.05$, 0.15, and 0.30 m, the Student peak-temperature errors are +39.14, $-20.47$, and +12.82 K. Its $T>1800$ K profile widths differ from CFD by $-3.70$, $-3.03$, and $-3.10$ mm, respectively (\cref{fig:profiles}). The corresponding maximum adjacent-point gradients are location dependent, which confirms that profile sharpness is less uniform than bulk hot-volume preservation.

Two orthogonal sections are used to verify that the central-slab observations are not restricted to one viewing plane. The $x=0\pm0.0025$ m slab contains 8,689 holdout cells, for which the Base, Teacher, and Student RMSE values are 46.699, 46.753, and 79.878 K. On the 1,088-cell $z=0.15\pm0.0025$ m slab, the corresponding values are 27.436, 28.107, and 58.359 K. The same model ordering is therefore obtained away from the primary visualization plane.

\begin{figure*}[!p]
\centering
\includegraphics[width=0.60\textwidth]{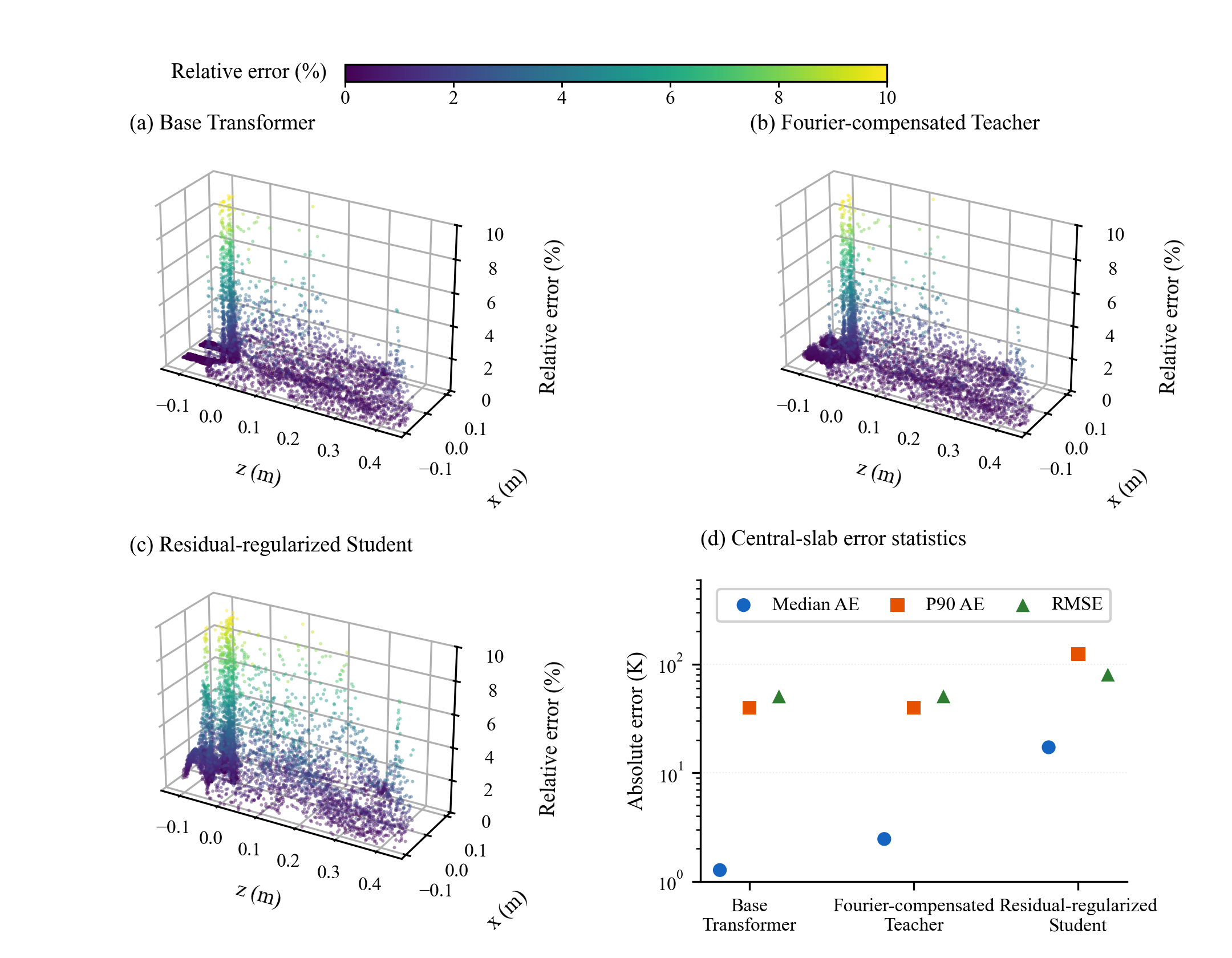}
\caption{Central-slab relative-error distributions and absolute-error summaries for the Base, Teacher, and Student.}
\label{fig:error}
\vspace{4pt}
\includegraphics[width=0.70\textwidth]{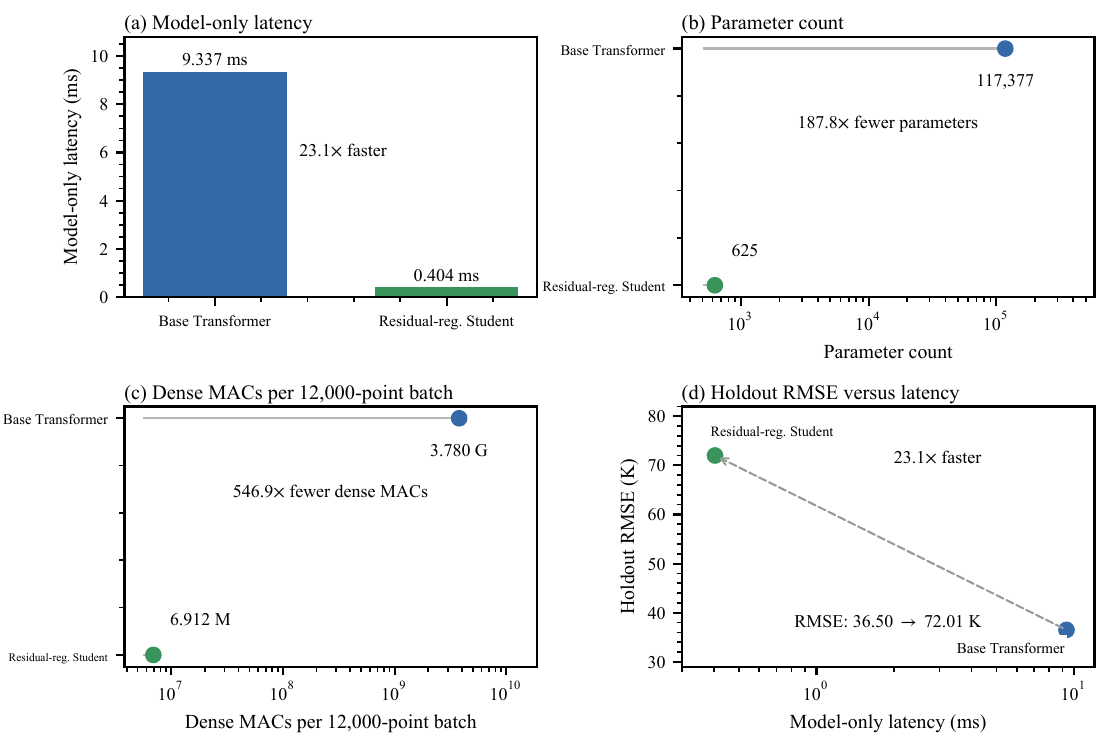}
\caption{Accuracy and deployment cost from the Base Transformer to the compact Student.}
\label{fig:cost}
\end{figure*}

The error fields in \cref{fig:error} reveal that the largest discrepancies are localized near steep reference gradients. For $k=24$, the Spearman correlations between AE and the reconstructed $|\nabla T|$ are 0.7511, 0.6536, and 0.6191 for the Base, Teacher, and Student. Median gradients in the top-1\% error cells are 17.32, 17.30, and 24.45 times those in the remaining cells. Approximately 77\% of the top-1\% cells lie at $z<0$. The sensitivity results in \cref{tab:gradient} show that these conclusions persist for $k=12$--30.

\begin{table*}[!tbp]
\centering
\caption{Gradient-based error localization for the representative neighborhood size $k=24$. The same ordering is obtained for $k=12$, 20, and 30.}
\label{tab:gradient}
\begin{tabular}{@{}rlrrr@{}}
\toprule
$k$ & Model & Spearman $\rho$ & Top-1\%/other gradient ratio & Top-1\% at $z<0$ (\%) \\
\midrule
24 & Base & 0.7511 & 17.32 & 77.81 \\
24 & Teacher & 0.6536 & 17.30 & 77.71 \\
24 & Student & 0.6191 & 24.45 & 77.31 \\
\bottomrule
\end{tabular}
\end{table*}

The computational results in \cref{fig:cost} quantify the compression achieved by the final Student. For a preloaded 12,000-point batch, the Base and Student require 3.780096 G and 6.912 M profiler-counted dense MACs, respectively, while mean model-only latency decreases from 9.337 to 0.404 ms. Parameter count is reduced from 117,377 to 625. The resulting reductions are 187.8-fold in parameters, 546.9-fold in counted dense MACs, and 23.1-fold in measured latency. This compact model preserves the global thermal structure required for rapid field interrogation, while the Base representation supplies the Teacher guidance that enables its construction.

\FloatBarrier

\section{Conclusions}

A staged Transformer-guided knowledge-distillation model has been established for compact reconstruction of a resolved three-dimensional combustor temperature field. The 117,377-parameter Base Transformer reconstructs the 202,255-cell spatial holdout with an RMSE of 36.504 K and $R^2=0.9956$. Guidance from the Fourier-compensated Teacher reduces Student RMSE by $1.205\pm0.336$ K across three controlled trials. The subsequent derivative regularization reduces the RMS magnitude of the selected thermal residual by 14.875\%, with a mean temperature-RMSE change of only +0.057 K. Distillation and residual regularization therefore provide complementary training signals within the same staged model.

The final 625-parameter Student achieves an RMSE of 72.009 K and $R^2=0.9829$. Its largest discrepancies are concentrated near steep thermal gradients, whereas the dominant hot-region geometry is retained. Over thresholds of 1600--2000 K, errors in high-temperature volume fraction remain below 0.63\%. At 1800 K, a volume-weighted IoU of 0.9482, a Dice coefficient of 0.9734, and a centroid error of 0.432 mm are obtained.

Relative to the Base representation used to guide its construction, the final Student is 187.8 times smaller in parameter count, requires 546.9 times fewer profiler-counted dense MACs, and reduces measured model-only latency by a factor of 23.1. The resulting model provides rapid access to the three-dimensional thermal structure while retaining explicit control over pointwise, spatial, and derivative-based fidelity. Incorporating operating-condition variables, coupled wall-temperature fields, and the full energy operator will extend the framework toward multi-condition combustor reconstruction.

\section*{CRediT authorship contribution statement}
\textbf{Yifan Wang:} Conceptualization, Methodology, Software, Validation, Formal analysis, Investigation, Data curation, Visualization, Writing -- original draft. \textbf{Hongyuan Di:} Conceptualization, Methodology, Supervision, Project administration, Writing -- review \& editing. \textbf{Chaojun Wang:} Resources, Supervision, Writing -- review \& editing. \textbf{Lixin Yang:} Validation, Supervision, Writing -- review \& editing.

\section*{Data availability}
The CFD exports, trained checkpoints, scaler objects, aligned holdout data, and analysis outputs supporting the reported results are available from the corresponding author upon reasonable request.

\section*{Declaration of competing interest}
The authors declare that they have no known competing financial interests or personal relationships that could have appeared to influence the work reported in this paper.

\section*{Declaration of generative AI and AI-assisted technologies in the manuscript preparation process}
During preparation of this manuscript, the authors used OpenAI ChatGPT for language editing and manuscript organization. The authors reviewed and revised the resulting text and take full responsibility for the content of the publication.

\bibliographystyle{elsarticle-num}
\bibliography{references}

\end{document}